\documentclass{article}
\usepackage[paperwidth=170mm,paperheight=240mm,left=17.5mm,right=17.5mm,top=20mm,bottom=20mm]{geometry}

\usepackage[T1]{fontenc}
\usepackage{lmodern}
\usepackage{amsmath,amssymb,graphicx,booktabs,array,flafter,float}
\usepackage{tikz}
\usetikzlibrary{decorations.pathmorphing,decorations.markings,arrows.meta}
\usepackage{caption}
\usepackage{cite}
\usepackage[hidelinks,breaklinks=true]{hyperref}
\usepackage{xurl}
\usepackage{xcolor}
\usepackage{hyperref}

\hypersetup{
    colorlinks=true,
    linkcolor=blue,      
    citecolor=red,       
    urlcolor=magenta,    
    filecolor=cyan       
}

\graphicspath{ {figures/} }

\numberwithin{equation}{section}
\newcommand{\LanHEP}{\texttt{LanHEP}}
\newcommand{\CalcHEP}{\texttt{CalcHEP}}
\newcommand{\micrOMEGAs}{\texttt{micrOMEGAs}}
\title{\textbf{Scalar Dark Matter\\via Higgs and Stückelberg Portals}}
\author{\normalsize Sayyed Mohammad Shahrokhi\textsuperscript{1} and Ahmad Mohamadnejad\thanks{mohamadnejad.a@lu.ac.ir}\textsuperscript{1}\\[8pt]
\small \textsuperscript{1}Department of Physics, Lorestan University, Khorramabad, Iran}
\date{}
\begin{document}
\maketitle
\begin{abstract}
We investigate a minimal extension of the Standard Model featuring a real scalar dark matter candidate coupled to a massive Stückelberg vector through Higgs and dark-sector portals, with kinetic mixing connecting the dark and electroweak gauge sectors. We study the thermal relic abundance, direct and indirect detection, dark matter self-interactions, and collider signatures. Our results show that the relic abundance is governed by the interplay between Higgs-mediated processes, scalar--vector interactions, resonant annihilation, and the opening of additional final states. In the relic-density-compatible parameter sample, the spin-independent dark matter--nucleon cross section spans nearly ten orders of magnitude and exhibits a precise dependence on the Higgs-portal coupling and scalar mass. The predicted annihilation rates are presented as complementary phenomenological observables, while the calculated self-interaction strengths remain far below the commonly adopted astrophysical reference values. We further examine the invisible Higgs decay and reconstruct a conditional tree-level envelope for the kinetic-mixing parameter as a function of the heavy neutral-vector mass. These results illustrate the complementary roles of the Higgs and Stückelberg portals in scalar dark matter phenomenology.
\end{abstract}
\tableofcontents
\vspace{1.5em}

\section{Introduction}
The Standard Model (SM) of particle physics provides a remarkably successful description of elementary particles and their interactions, with its predictions tested to high precision at LEP, the LHC, and other experimental facilities \cite{ParticleDataGroup:2024cfk}. Nevertheless, it cannot account for several established observations, most notably the existence of dark matter (DM). Cosmological observations, particularly those of the Planck satellite, indicate that DM constitutes approximately $26\%$ of the total energy density of the Universe and about $84\%$ of its matter content \cite{Planck:2018vyg}. Since none of the known SM particles provides a viable cold DM candidate, extending the SM with a stable, electrically neutral particle remains one of the central directions in particle physics and cosmology \cite{Bertone:2004pz,Feng:2010gw,Cirelli:2024ssz}.

Among the simplest extensions capable of accommodating DM are models containing a real scalar singlet stabilized by a discrete $\mathbb{Z}_2$ symmetry. In such constructions, the scalar communicates with the SM primarily through the Higgs portal, represented by the gauge-invariant interaction $(H^\dagger H)S^2$ \cite{Silveira:1985rk,McDonald:1993ex,Burgess:2000yq}. This framework is particularly appealing because of its minimal field content, renormalizability, and direct connection to Higgs phenomenology. Its implications for thermal freeze-out, direct detection, and collider observables have been extensively investigated, including comprehensive studies of the allowed parameter space \cite{Cline:2013gha,Arcadi:2017kky}. Despite its simplicity, the scalar singlet framework provides a useful setting in which to examine the complementarity between cosmological, astrophysical, and collider probes of DM.

An alternative and equally well-motivated possibility is that the dark sector contains an additional Abelian gauge symmetry, $U(1)_D$, whose gauge boson is commonly referred to as the dark photon. The dark and visible sectors can communicate through kinetic mixing between the dark gauge field-strength tensor and the SM hypercharge field-strength tensor \cite{Holdom:1985ag,Fabbrichesi:2020wbt}. This renormalizable interaction introduces a connection between the dark photon and the SM neutral gauge-boson sector, potentially leading to observable effects in collider experiments, electroweak precision observables, and dedicated dark-photon searches \cite{Caputo:2026pdw}. In particular, the resulting neutral gauge-boson mass mixing makes the phenomenology dependent not only on the dark-vector mass but also on the kinetic-mixing parameter and the electroweak input quantities \cite{deBlas:2021wap,Loizos:2023xbj}.

The mass of an additional Abelian gauge boson need not originate from a conventional dark Higgs mechanism. It can instead be introduced through the Stückelberg mechanism, which provides a gauge-invariant mass term without requiring an additional symmetry-breaking scalar field \cite{Stueckelberg:1938hvi,Kors:2004dx}. This possibility is particularly useful in minimal dark-sector constructions, where one aims to introduce a massive vector mediator while keeping the particle content economical. Furthermore, interactions between the Stückelberg vector and the SM Higgs doublet can generate an additional contribution to the vector mass after electroweak symmetry breaking, allowing the dark-vector sector to be connected directly to the Higgs sector.

In this work, we investigate a framework that combines these ingredients by introducing a real scalar DM candidate $S$ and a massive Abelian vector field $V_\mu$. The scalar is stabilized by an exact $\mathbb{Z}_2$ symmetry, whereas the vector mass originates from the Stückelberg mechanism. In addition to kinetic mixing with the SM hypercharge gauge field, the model contains Higgs--scalar and Higgs--vector portal interactions, as well as scalar--vector interactions. In particular, the derivative interaction $S(\partial_\mu S)V^\mu$, involving the gauge-invariant Stückelberg vector $V_\mu$, provides additional momentum-dependent interactions between the scalar and vector sectors. The model also includes the quartic interaction $S^2V_\mu V^\mu$, which contributes to scalar-pair annihilation into neutral vector bosons. Since the scalar is the only $\mathbb{Z}_2$-odd particle, it constitutes the DM candidate considered throughout this work, while the massive vector acts as a mediator rather than an additional relic component.

The simultaneous presence of these interactions gives rise to several complementary phenomenological effects. The Higgs portal controls the leading spin-independent DM--nucleon scattering amplitude and contributes to annihilation into SM final states, whereas the scalar--vector interactions open additional annihilation channels involving the neutral vector mass eigenstates. Their interplay can therefore modify the thermal relic abundance and produce distinct predictions for present-day annihilation rates. An important feature of the derivative interaction is that, for a real scalar and a conserved nucleon vector current, its contribution to elastic DM--nucleon scattering vanishes in the zero-momentum-transfer limit. Consequently, the leading spin-independent direct-detection signal is governed predominantly by the Higgs portal. The same derivative interaction nevertheless contributes to scalar self-scattering, whose astrophysical implications depend on the scattering kinematics and the characteristic DM velocity \cite{Tulin:2017ara,Randall:2008ppe,Rocha:2012jg,Kaplinghat:2015aga}.

The purpose of this work is to investigate the interplay of these interactions through a systematic phenomenological analysis. Our analysis covers the dependence of the relic density on the scalar and vector masses and portal couplings, including resonant annihilation and the opening of additional final states. We further examine the spin-independent DM--nucleon scattering cross section and its dependence on the Higgs-portal coupling, together with the corresponding present-day annihilation rates. The latter are reported as phenomenological predictions rather than used to exclude parameter points, given the astrophysical uncertainties associated with cosmic-ray and gamma-ray observations \cite{Lee:2015fea,Conrad:2017pms,Murgia:2020dzu}. We also calculate the elastic self-scattering cross section per unit DM mass at a fixed characteristic relative velocity and compare it with representative astrophysical reference values.

Finally, we investigate the collider implications of the model through the invisible Higgs decay $h\to SS$ and the kinetic-mixing structure of the neutral gauge-boson sector. The invisible Higgs branching ratio is confronted with the available ATLAS and CMS limits \cite{ATLAS:2023tkt,CMS:2023sdw}. For the kinetic-mixing parameter, we reconstruct a conditional tree-level mass-dependent envelope using specified electroweak input intervals. This construction illustrates the dependence of the mixing parameter on the neutral gauge-boson masses but is not intended to represent a global electroweak precision fit or an experimental exclusion region.

The paper is organized as follows. In Section~\ref{section2}, we introduce the model Lagrangian, discuss the neutral gauge-boson kinetic and mass mixing, and specify the independent parameters and theoretical consistency conditions. Section~\ref{section3} is devoted to the dark matter phenomenology, including thermal relic abundance, direct and indirect detection, and elastic self-interactions. In Section~\ref{section4}, we investigate the collider implications through invisible Higgs decays and the kinetic-mixing parameter. Finally, Section~\ref{section5} presents our conclusions.

\section{The Model} \label{section2}
\subsection{The Lagrangian}
We consider a dark-sector extension of the SM containing a real scalar field $S$ and a massive Abelian vector field $V_\mu$. The vector mass is introduced through the Stückelberg mechanism. Under a $U(1)_D$ gauge transformation,
\begin{equation}
 V_\mu\longrightarrow V_\mu+\partial_\mu\alpha,\qquad \sigma\longrightarrow\sigma-\alpha,
\end{equation}
where $\alpha$ is the gauge parameter and $\sigma$ is the Stückelberg field. The combination
\begin{equation}
 V'_\mu\equiv V_\mu+\partial_\mu\sigma
\end{equation}
is therefore gauge invariant and has mass dimension one.

The Lagrangian relevant to the present analysis is
\begin{equation}\label{eq:lagrangian}
\begin{aligned}
\mathcal{L}={}&\mathcal{L}_{\mathrm{SM}}-\frac14 V'_{\mu\nu}V'^{\mu\nu}+\frac{\epsilon}{2\cos\theta_W}B_{\mu\nu}V'^{\mu\nu}+\frac12\partial_\mu S\,\partial^\mu S\\
&+\frac12 M^2 V'_\mu V'^{\mu}+g_{SV}S(\partial_\mu S)V'^{\mu}+\lambda_{HV}(H^\dagger H)V'_\mu V'^{\mu}\\
&+\lambda_{SV}S^2 V'_\mu V'^{\mu}-V(H,S),
\end{aligned}
\end{equation}
with
\begin{equation}
 B_{\mu\nu}=\partial_\mu B_\nu-\partial_\nu B_\mu,\qquad V'_{\mu\nu}=\partial_\mu V'_\nu-\partial_\nu V'_\mu.
\end{equation}
Here $\mathcal L_{\mathrm{SM}}$ denotes the SM terms without Higgs potential. The field $B_\mu$ is the hypercharge gauge field, and $B_{\mu\nu}$ and $V'_{\mu\nu}$ are Abelian field strengths. The symbol $\theta_W$ denotes the weak mixing angle. The parameter $M^2$ multiplies the St\"uckelberg mass operator before electroweak symmetry breaking. All $\lambda$ couplings, $g_{SV}$, and $\epsilon$ are dimensionless. We take the scalar potential to be
\begin{equation}
 V(H,S)=-\mu_H^2(H^\dagger H)+\lambda_H(H^\dagger H)^2-\frac12\mu_S^2 S^2+\frac14\lambda_S S^4+\frac{\lambda_{HS}}2(H^\dagger H)S^2.
\end{equation}
Here $H$ is the SM Higgs doublet. The transformation $S\to -S$ is imposed as an exact $\mathbb{Z}_2$ symmetry, with the other fields even. Provided that this symmetry remains unbroken, $S$, the only $\mathbb{Z}_2$-odd species, is stable. We adopt a single-component dark-matter interpretation in which $S$ accounts for all of the DM. The gauge-invariant vector $V'_\mu$ belongs to the dark sector but is not assigned a dark-matter relic component: the scalar's stabilizing symmetry does not protect it, and nonzero kinetic mixing allows its massive dark-vector mass eigenstate to decay to SM particles. In unitary gauge, where $\sigma=0$, the gauge-invariant vector $V'_\mu$ is replaced by $V_\mu$.

After electroweak symmetry breaking, we write
\begin{equation}
 H=\frac{1}{\sqrt{2}}\begin{pmatrix}0\\\nu+h\end{pmatrix},\qquad \nu=\frac{2M_W\sin\theta_W}{e}\simeq246\ \mathrm{GeV}.
\end{equation}
Here $h$ is the physical Higgs excitation, and $\nu$ is its vacuum expectation value. The vector mass parameter before diagonalizing the neutral gauge-boson sector is then
\begin{equation}
 M_V^2=M^2+\lambda_{HV}\nu^2.
\end{equation}

The kinetic-mixing term in Lagrangian~\eqref{eq:lagrangian} makes the hypercharge and dark-vector kinetic terms noncanonical. It is convenient to define
\begin{equation}
 \delta\equiv\frac{\epsilon}{\cos\theta_W},\quad \eta\equiv\frac{\delta}{\sqrt{1-\delta^2}},\quad \kappa\equiv\frac{1}{\sqrt{1-\delta^2}}.
\end{equation}
The quantities $\delta$, $\eta$, and $\kappa$ are dimensionless auxiliary mixing and normalization factors, not additional independent parameters. The kinetic terms are diagonalized by the following nonorthogonal change of field basis:
\begin{equation}\label{eq:kinetic-fields}
\begin{aligned}
 B_\mu&=\widehat B_\mu+\eta \widetilde V_\mu,\\
 W^3_\mu&=\widehat W^3_\mu,\qquad V_\mu=\kappa \widetilde V_\mu.
\end{aligned}
\end{equation}
A positive-definite kinetic matrix requires $\delta^2<1$. In Eq.~\eqref{eq:kinetic-fields}, the hatted field $\widehat B_\mu$ is a canonically normalized hypercharge-basis field, and $\widetilde V_\mu$ is the canonically normalized dark-vector-basis field; neither is yet a massive physical eigenstate. The shift $B_\mu=\widehat B_\mu+\eta\widetilde V_\mu$ cancels the mixed field-strength term, while the rescaling $V_\mu=\kappa\widetilde V_\mu$ restores the coefficient $-1/4$ of the dark-vector kinetic term. The neutral weak field is unchanged, $W^3_\mu=\widehat W^3_\mu$, because it has no kinetic mixing in Lagrangian~\eqref{eq:lagrangian}. 

The usual weak-angle rotation of these canonical electroweak fields defines
\[
 A_\mu=\cos\theta_W\widehat B_\mu+\sin\theta_W\widehat W^3_\mu,
 \qquad Z_{0\mu}=-\sin\theta_W\widehat B_\mu+\cos\theta_W\widehat W^3_\mu.
\]
Here $A_\mu$ is the massless electromagnetic field, whereas $Z_{0\mu}$ is the Standard-Model-like neutral combination before its remaining mass mixing with $\widetilde V_\mu$ is removed. The subscript zero denotes this intermediate basis, not a massless state. Indeed, the neutral Higgs mass term is proportional to $(Z_{0\mu}-\sin\theta_W\eta\widetilde V_\mu)^2$ and contains no $A_\mu$. Thus the photon separates exactly, while the two massive fields still mix.

Once the massless photon has been separated, the massive neutral sector is described by mixing between the Standard-Model-like state $Z_0$ and the canonically normalized dark vector $\widetilde V$. In this basis, the mass matrix is
\begin{equation}\label{eq:massmatrix}
 \mathcal M^2_{\mathrm{neutral}}=\begin{pmatrix}m_{Z_0}^2&\Delta^2\\\Delta^2&m_{\widetilde V}^2\end{pmatrix},
\end{equation}
where
\begin{equation}
 m_{Z_0}^2=\frac{M_W^2}{\cos^2\theta_W},\quad m_{\widetilde V}^2=\sin^2\theta_W\,\eta^2 m_{Z_0}^2+\frac{M_V^2}{1-\delta^2},\quad \Delta^2=-\sin\theta_W\,\eta\,m_{Z_0}^2.
\end{equation}
Here $m_{Z_0}^2$ and $m_{\widetilde V}^2$ are diagonal matrix entries before mass diagonalization. The two eigenvalues of this matrix define the physical $Z$ and $Z'$ masses:
\begin{equation}
\begin{aligned}
 m_{Z'}^2&=\frac12\left[m_{Z_0}^2+m_{\widetilde V}^2+\sqrt{\left(m_{\widetilde V}^2-m_{Z_0}^2\right)^2+4\Delta^4}\right],\\
 m_Z^2&=\frac12\left[m_{Z_0}^2+m_{\widetilde V}^2-\sqrt{\left(m_{\widetilde V}^2-m_{Z_0}^2\right)^2+4\Delta^4}\right].
\end{aligned}
\end{equation}
We consider the parameter region in which the heavier state is denoted by $Z'$.
The rotation angle $\xi$ that diagonalizes the massive neutral sector satisfies
\begin{equation}
 \tan(2\xi)=\frac{2\Delta^2}{m_{\widetilde V}^2-m_{Z_0}^2}.
\end{equation}
In the convention used here, this orthogonal mass rotation is $Z_{0\mu}=\cos\xi\,Z_\mu+\sin\xi\,Z'_\mu$ and $\widetilde V_\mu=-\sin\xi\,Z_\mu+\cos\xi\,Z'_\mu$, with the angle branch chosen consistently with the stated mass ordering and continuously connected to the unmixed heavy-dark-vector limit. Combining the kinetic transformation, the weak-angle rotation, and the massive-sector rotation gives the original neutral gauge fields in terms of the physical fields $A_\mu$, $Z_\mu$, and $Z'_\mu$:
\begin{equation}
\begin{aligned}
 B_\mu&=\cos\theta_W A_\mu+(-\sin\theta_W\cos\xi-\eta\sin\xi)Z_\mu\\
 &\quad+(-\sin\theta_W\sin\xi+\eta\cos\xi)Z'_\mu,\\
 W^3_\mu&=\sin\theta_W A_\mu+\cos\theta_W\cos\xi\,Z_\mu+\cos\theta_W\sin\xi\,Z'_\mu,\\
 V_\mu&=-\kappa\sin\xi\,Z_\mu+\kappa\cos\xi\,Z'_\mu.
\end{aligned}
\end{equation}
With the physical-field decomposition established, we now specify the parameter space used for the phenomenological analysis.

\subsection{Parameter Space}
For the phenomenological analysis, we use the following seven independent parameters:
\begin{equation}
 \{m_S,\ m_{Z'},\ \lambda_{HS},\ \lambda_{SV},\ g_{SV},\ \lambda_{HV},\ \lambda_S\}.
\end{equation}
For given values of these parameters, one obtains
\begin{equation} \label{2-16}
\begin{aligned}
\Delta^2&=-\sqrt{(m_{Z_0}^2-m_{Z'}^2)(m_Z^2-m_{Z_0}^2)},\\
\delta&=-\frac{\Delta^2}{\sqrt{\sin^2\theta_W m_{Z_0}^4+\Delta^4}},\\
M^2&=(1-\delta^2)\left(m_Z^2+m_{Z'}^2-m_{Z_0}^2-\sin^2\theta_W\eta^2 m_{Z_0}^2\right)-\lambda_{HV}\nu^2,\\
\lambda_H&=\frac{m_h^2}{2\nu^2},\qquad \mu_H^2=\frac{m_h^2}{2},\qquad \mu_S^2=\frac{\lambda_{HS}}2\nu^2-m_S^2.
\end{aligned}
\end{equation}
A real reconstruction requires $m_Z^2\leq m_{Z_0}^2\leq m_{Z'}^2$, which makes the radicand nonnegative; the formulas do not define a physical point outside this domain. These reconstructed parameters must be checked against the physical consistency conditions.
Table~\ref{tab:parameters} summarizes the parameter ranges used to guide the scan. The logarithmic scan ranges are numerical choices intended to cover several orders of magnitude.

\begin{table}[!htbp]
\centering
\resizebox{\linewidth}{!}{%
\begin{tabular}{llclc}
\toprule
Parameter & Symbol & Domain & Typical range & scan type\\
\midrule
Higgs-dark-vector coupling & $\lambda_{HV}$ & $0\leq\lambda_{HV}\leq4\pi$ & $10^{-3}$--$10^{-2}$ & Log\\
Dark sector quartic coupling & $\lambda_{SV}$ & $0\leq\lambda_{SV}\leq4\pi$ & $10^{-2}$--$1$ & Log\\
Scalar self-coupling & $\lambda_S$ & $0\leq\lambda_S\leq4\pi$ & $10^{-3}$--$10^{-2}$ & Log\\
Higgs-portal coupling & $\lambda_{HS}$ & $0\leq\lambda_{HS}\leq4\pi$ & $10^{-5}$--$10^{-1}$ & Log\\
Scalar DM mass & $m_S$ & $m_S>0$ & $50$--$1000\ \mathrm{GeV}$ & Log\\
Dark vector mass & $m_{Z'}$ & $m_{Z'}>m_Z$ & $100$--$1000\ \mathrm{GeV}$ & Log\\
Dark sector derivative coupling & $g_{SV}$ & $0\leq g_{SV}\leq4\pi$ & $10^{-2}$--$1$ & Log\\
\bottomrule
\end{tabular}}
\caption{Scan parameters and their representative ranges.}\label{tab:parameters}
\end{table}

The parameter choices must yield a stable scalar potential, a consistent neutral-vector spectrum, and phenomenologically viable DM. Several theoretical and experimental conditions must be assessed before declaring a point viable. Specifically, the scalar quartic couplings are required to remain within perturbativity bounds below $4\pi$. Vacuum stability demands that the potential is bounded from below, implying $\lambda_H>0$, $\lambda_S>0$, and $\lambda_{HS}>-2\sqrt{\lambda_H\lambda_S}$. The predicted DM relic abundance $\Omega_{\mathrm{DM}}h^2$ is compared with the Planck determination of $0.120\pm0.001$ in the base-$\Lambda$CDM cosmology \cite{Planck:2018vyg}. Furthermore, the spin-independent direct detection scattering rate must be compatible with relevant experimental limits from PandaX-II and LZ, and annihilation rates must be consistent with applicable gamma-ray and cosmic microwave background constraints. For SM-like Higgs production, the ATLAS invisible-decay combination gives the reference bound $\mathrm{BR}_{\mathrm{inv}}<0.107$ at 95\% confidence level \cite{ATLAS:2023tkt}; its production and decay assumptions must be checked in this model. Dark-photon searches additionally constrain the allowed values of $\epsilon$ and $m_{Z'}$. Finally, theoretical consistency requires kinetic-term positivity with $\delta^2<1$ (equivalently $\epsilon^2<\cos^2\theta_W$), and the mass ordering $m_{Z'}>m_Z$. No separate sign restriction is imposed on the parameter $M^2$: after electroweak symmetry breaking the vector mass depends on $M_V^2=M^2+\lambda_{HV}\nu^2$, and the physical massive neutral eigenvalues must remain positive. This broken-vacuum mass condition does not by itself establish global stability or perturbative validity.

\section{Dark Matter Phenomenology} \label{section3}
\subsection{Relic Density}
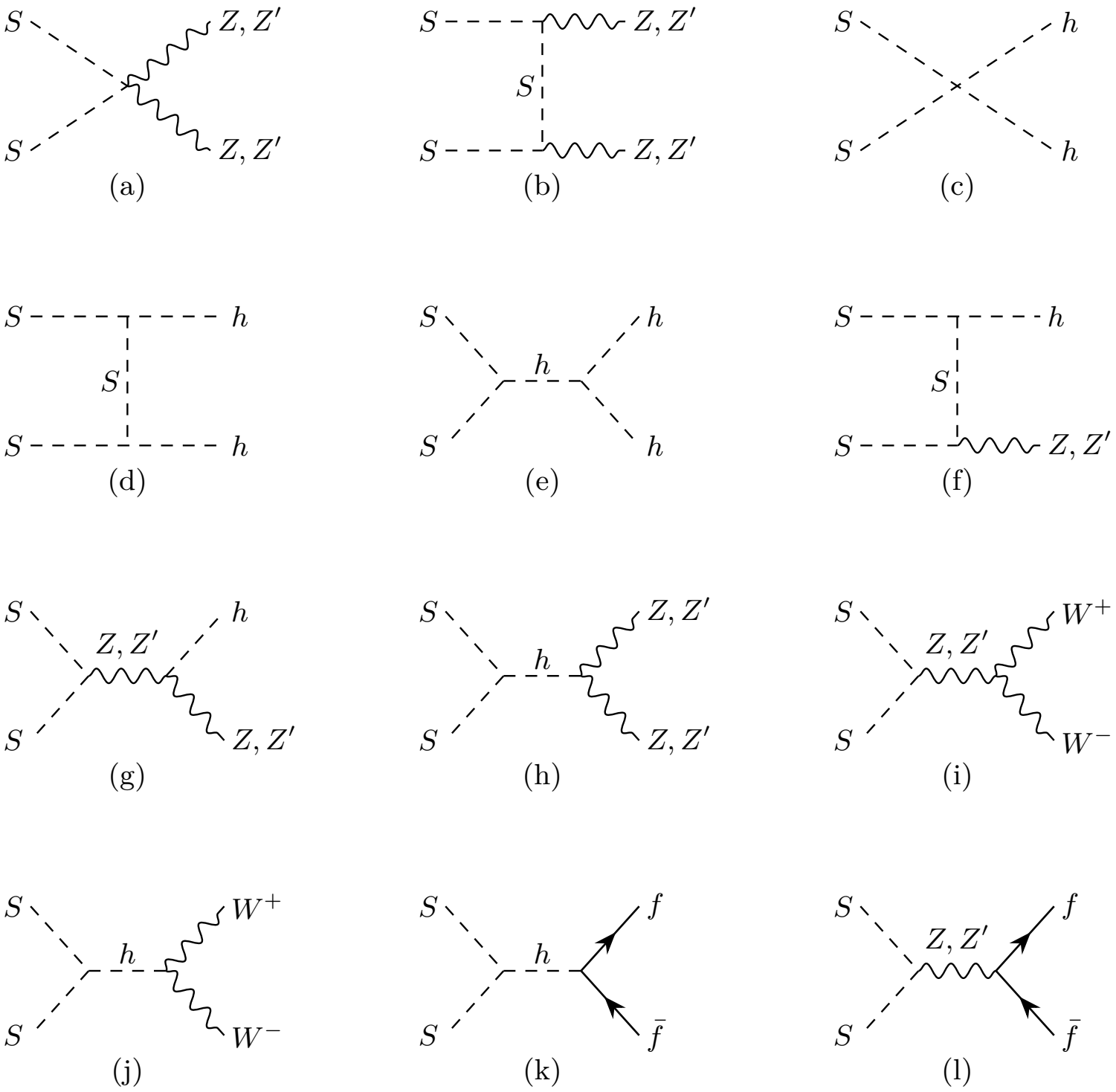
\begin{figure}[!htbp]
\centering

\begin{tikzpicture}[x=1cm,y=1cm,
 scale=0.82, transform shape,
 scalar/.style={line width=.45pt,dash pattern=on 3pt off 2.5pt},
 vector/.style={line width=.45pt,decorate,decoration={snake,amplitude=.65mm,segment length=2.2mm,post length=0pt}},
 fermion/.style={line width=.5pt,postaction={decorate},decoration={markings,mark=at position .60 with {\arrow{Stealth[length=2mm,width=1.5mm]}}}},
 every node/.style={font=\small,inner sep=2pt}]
\path[use as bounding box] (0,0) rectangle (13.4,15.9);
\begin{scope}[shift={(2.15,14.4)}]
\draw[scalar] (-1.05,.7) node[left]{$S$} -- (0,0);
\draw[scalar] (-1.05,-.7) node[left]{$S$} -- (0,0);
\draw[vector] (0,0) -- (.9,.7) node[right]{$Z,Z'$};
\draw[vector] (0,0) -- (.9,-.7) node[right]{$Z,Z'$};
\node at (0,-1.1) {(a)};
\end{scope}
\begin{scope}[shift={(6.65,14.4)}]
\draw[scalar] (-1.05,.7) node[left]{$S$} -- (0,.7);
\draw[scalar] (-1.05,-.7) node[left]{$S$} -- (0,-.7);
\draw[scalar] (0,.7) -- (0,-.7) node[midway,left]{$S$};
\draw[vector] (0,.7) -- (.9,.7) node[right]{$Z,Z'$};
\draw[vector] (0,-.7) -- (.9,-.7) node[right]{$Z,Z'$};
\node at (0,-1.1) {(b)};
\end{scope}
\begin{scope}[shift={(11.15,14.4)}]
\draw[scalar] (-1.05,.7) node[left]{$S$} -- (1.05,-.7) node[right]{$h$};
\draw[scalar] (-1.05,-.7) node[left]{$S$} -- (1.05,.7) node[right]{$h$};
\node at (0,-1.1) {(c)};
\end{scope}
\begin{scope}[shift={(2.15,11.2)}]
\draw[scalar] (-1.05,.7) node[left]{$S$} -- (1.05,.7) node[right]{$h$};
\draw[scalar] (-1.05,-.7) node[left]{$S$} -- (1.05,-.7) node[right]{$h$};
\draw[scalar] (0,.7) -- (0,-.7) node[midway,left]{$S$};
\node at (0,-1.1) {(d)};
\end{scope}
\begin{scope}[shift={(6.65,11.2)}]
\draw[scalar] (-1.05,.7) node[left]{$S$} -- (-.42,0) -- (-1.05,-.7) node[left]{$S$};
\draw[scalar] (-.42,0) -- (.42,0) node[midway,above]{$h$};
\draw[scalar] (1.05,.7) node[right]{$h$} -- (.42,0) -- (1.05,-.7) node[right]{$h$};
\node at (0,-1.1) {(e)};
\end{scope}
\begin{scope}[shift={(11.15,11.2)}]
\draw[scalar] (-1.05,.7) node[left]{$S$} -- (.9,.7) node[right]{$h$};
\draw[scalar] (-1.05,-.7) node[left]{$S$} -- (0,-.7);
\draw[scalar] (0,.7) -- (0,-.7) node[midway,left]{$S$};
\draw[vector] (0,-.7) -- (.9,-.7) node[right]{$Z,Z'$};
\node at (0,-1.1) {(f)};
\end{scope}
\begin{scope}[shift={(2.15,8.0)}]
\draw[scalar] (-1.05,.7) node[left]{$S$} -- (-.42,0) -- (-1.05,-.7) node[left]{$S$};
\draw[vector] (-.42,0) -- (.42,0) node[midway,above=3pt]{$Z,Z'$};
\draw[scalar] (.42,0) -- (1.05,.7) node[right]{$h$};
\draw[vector] (.42,0) -- (1.05,-.7) node[right]{$Z,Z'$};
\node at (0,-1.1) {(g)};
\end{scope}
\begin{scope}[shift={(6.65,8.0)}]
\draw[scalar] (-1.05,.7) node[left]{$S$} -- (-.42,0) -- (-1.05,-.7) node[left]{$S$};
\draw[scalar] (-.42,0) -- (.42,0) node[midway,above]{$h$};
\draw[vector] (.42,0) -- (1.05,.7) node[right]{$Z,Z'$};
\draw[vector] (.42,0) -- (1.05,-.7) node[right]{$Z,Z'$};
\node at (0,-1.1) {(h)};
\end{scope}
\begin{scope}[shift={(11.15,8.0)}]
\draw[scalar] (-1.05,.7) node[left]{$S$} -- (-.42,0) -- (-1.05,-.7) node[left]{$S$};
\draw[vector] (-.42,0) -- (.42,0) node[midway,above=3pt]{$Z,Z'$};
\draw[vector] (.42,0) -- (1.05,.7) node[right]{$W^+$};
\draw[vector] (.42,0) -- (1.05,-.7) node[right]{$W^-$};
\node at (0,-1.1) {(i)};
\end{scope}
\begin{scope}[shift={(2.15,4.8)}]
\draw[scalar] (-1.05,.7) node[left]{$S$} -- (-.42,0) -- (-1.05,-.7) node[left]{$S$};
\draw[scalar] (-.42,0) -- (.42,0) node[midway,above]{$h$};
\draw[vector] (.42,0) -- (1.05,.7) node[right]{$W^+$};
\draw[vector] (.42,0) -- (1.05,-.7) node[right]{$W^-$};
\node at (0,-1.1) {(j)};
\end{scope}
\begin{scope}[shift={(6.65,4.8)}]
\draw[scalar] (-1.05,.7) node[left]{$S$} -- (-.42,0) -- (-1.05,-.7) node[left]{$S$};
\draw[scalar] (-.42,0) -- (.42,0) node[midway,above]{$h$};
\draw[fermion] (.42,0) -- (1.05,.7) node[right]{$f$};
\draw[fermion] (1.05,-.7) node[right]{$\bar f$} -- (.42,0);
\node at (0,-1.1) {(k)};
\end{scope}
\begin{scope}[shift={(11.15,4.8)}]
\draw[scalar] (-1.05,.7) node[left]{$S$} -- (-.42,0) -- (-1.05,-.7) node[left]{$S$};
\draw[vector] (-.42,0) -- (.42,0) node[midway,above=3pt]{$Z,Z'$};
\draw[fermion] (.42,0) -- (1.05,.7) node[right]{$f$};
\draw[fermion] (1.05,-.7) node[right]{$\bar f$} -- (.42,0);
\node at (0,-1.1) {(l)};
\end{scope}
\end{tikzpicture}
\vspace{-3cm}
\caption{Tree-level Feynman diagrams mediating DM pair annihilation into dark sector mediators and SM particles.}\label{fig:annihilation}
\end{figure}

The quantitative evolution of the DM number density $n_S$ is governed by the single Boltzmann equation, assuming the dark sector remains in thermal equilibrium with the SM during the early stages of the universe. To perform a precise numerical analysis of the relic abundance, we implement the model Lagrangian into \LanHEP{} \cite{Semenov:2008jy} to generate the necessary Feynman rules. These rules are then utilized by \CalcHEP{} \cite{Belyaev:2012qa} to compute the relevant cross-sections. Finally, \micrOMEGAs{} \cite{Belanger:2026asz} is employed to solve the Boltzmann equation numerically:
\begin{equation}
 \frac{dn_S}{dt}+3Hn_S=-\langle\sigma v\rangle\left(n_S^2-(n_S^{\mathrm{eq}})^2\right),
\end{equation}
where $H$ is the Hubble expansion rate, $n_S^{\mathrm{eq}}$ is the equilibrium number density, and $\langle\sigma v\rangle$ is the thermally averaged annihilation cross section times relative speed. The total annihilation cross-section encompasses all possible channels into SM particles as well as into the dark vector $Z'$.
The primary annihilation diagrams for the dark scalar $S$ are illustrated in Figure.~\ref{fig:annihilation}.

Panels (a) and (b) show $SS\to V_iV_j$, with $V_i,V_j\in\{Z,Z'\}$: the four-point contact interaction in (a) originates from $\lambda_{SV}S^2V'_\mu V'^{\mu}$, while the scalar-exchange diagram in (b) involves two derivative $SSV_i$ vertices induced by $g_{SV}S(\partial_\mu S)V'^{\mu}$. Panels (c), (d), and (e) describe $SS\to hh$ through the Higgs-portal contact interaction, $t$-channel $S$ exchange, and $s$-channel $h$ exchange, respectively. Panel (f), unlike (c)--(e), has the mixed final state $hV_i$ and an internal $S$ propagator; it combines a Higgs-portal vertex with a derivative scalar--vector vertex.
Panel (g) depicts $SS\to hV_i$ through an $s$-channel $Z$ or $Z'$ mediator. Panel (h) shows $SS\to V_iV_j$ through $s$-channel Higgs exchange. Panels (i) and (j) show $SS\to W^+W^-$ through neutral-vector and Higgs exchange, respectively. Finally, panels (k) and (l) depict $SS\to f\bar f$ through $s$-channel $h$ and $Z/Z'$ exchange, respectively.

The present-day relic density \(\Omega_{DM} h^2\) is directly proportional to the freeze-out number density \(n_S\), via \(\Omega_{DM} h^2 = m_S n_S h^2 / \rho_c\) (where \(h = H_0/(100\,\mathrm{km\,s^{-1}\,Mpc^{-1}})\) is the reduced Hubble constant and \(\rho_c\) is the critical density of the Universe).

\begin{figure}[!htbp]
\centering
\includegraphics[width=0.7\linewidth]{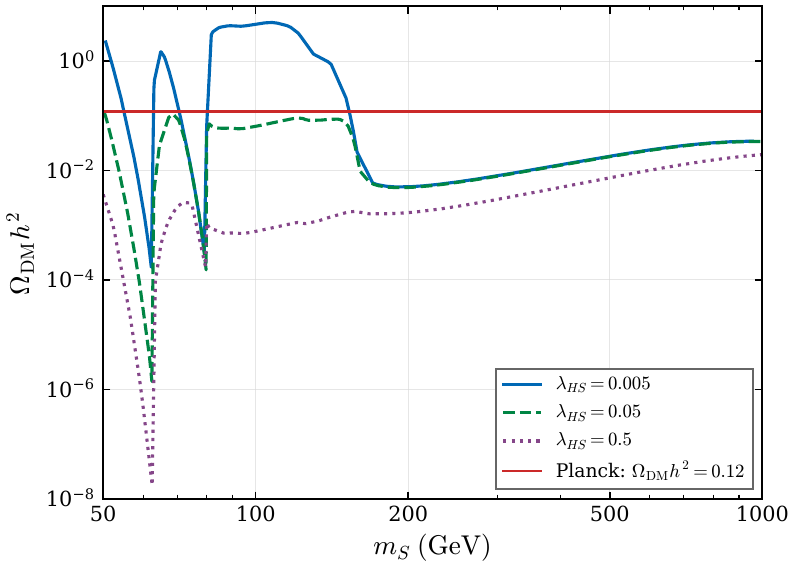}
\caption{DM relic density as a function of the scalar mass $m_S$ for $\lambda_{HS}=0.005$ (blue solid), $0.05$ (green dashed), and $0.5$ (purple dotted). The fixed independent inputs are $m_{Z'}=160\ \mathrm{GeV}$, $\lambda_{SV}=0.1$, $\lambda_{HV}=0.01$, $\lambda_S=0.1$, and $g_{SV}=0.1$.}\label{fig:relic-ms}
\end{figure}

Figure~\ref{fig:relic-ms} shows how the scalar Higgs portal modifies the predicted relic abundance across the sampled mass range, with increasing $\lambda_{HS}$ generally lowering it. This follows from the $hSS$ and $hhSS$ interactions: the Higgs-mediated processes in panels (j) and (k) of Fig.~\ref{fig:annihilation} scale as $\lambda_{HS}$ at fixed kinematics, while panels (c)--(e) feed Higgs-pair production once accessible. Where a Higgs-mediated channel dominates and changes in mediator width and competing amplitudes are negligible, $\langle\sigma v\rangle\propto\lambda_{HS}^{2}$ and hence $\Omega_{\mathrm{DM}}h^2\propto\lambda_{HS}^{-2}$: stronger annihilation sustains equilibrium longer and leaves a smaller thermal relic. These are approximate freeze-out scalings, not exact near thresholds or resonances, where thermal averaging is essential \cite{Gondolo:1990dk,Griest:1990kh}. For example, interpolating at $m_S=100\ \mathrm{GeV}$ gives abundances of roughly $4.68$, $0.0639$, and $7.69\times10^{-4}$ for the three increasing couplings, so tenfold coupling increases reduce the abundance by factors of about $73$ and $83$---consistent with strong Higgs-portal sensitivity.

The most prominent low-mass dips arise at sampled masses near half the Higgs mass, with abundances dropping to roughly $\sim10^{-8}$. Such a location is consistent with resonantly enhanced annihilation through the Higgs propagator, whose resonant factor behaves as $|\mathcal{M}_h|^2\propto\lambda_{HS}^{2}/[(s-m_h^2)^2+m_h^2\Gamma_h^2]$; a consistent calculation must likewise incorporate the allowed invisible decay $h\to SS$, which can alter the total Higgs width as the portal coupling increases \cite{Cline:2013gha}. A second narrow structure appears near $m_S\simeq80\ \mathrm{GeV}$, close to $m_{Z'}/2$, and corresponds to a resonant enhancement. Away from these narrow structures, thresholds and channel competition explain slope changes and broad maxima: opening a new final state increases depletion and lowers the abundance, while a maximum signals inefficient depletion between more effective regions. Relevant scales include Higgs-mediated $WW$/$ZZ$ production, Higgs-pair production near $m_S\simeq125\ \mathrm{GeV}$ (panels (c)--(e)), and $Z'Z'$ production near $m_S\simeq160\ \mathrm{GeV}$ (panels (a) and (h)). The decline toward the vector-pair threshold is most pronounced for the two smaller portal couplings, followed by broad minima near $190$--$196\ \mathrm{GeV}$. The apparent overlap is also nonuniform: above the vector-pair threshold the $\lambda_{HS}=0.005$ and $0.05$ curves nearly coincide, with interpolated abundances differing by only about $2.7\%$ at $m_S=200\ \mathrm{GeV}$ and about $1.9\%$ at $500\ \mathrm{GeV}$. This weak sensitivity is consistent with a substantial contribution governed by the fixed scalar--vector interaction (contact diagram, panel (a)) rather than by the varying Higgs portal.

\begin{figure}[!htbp]
\centering
\includegraphics[width=0.7\linewidth]{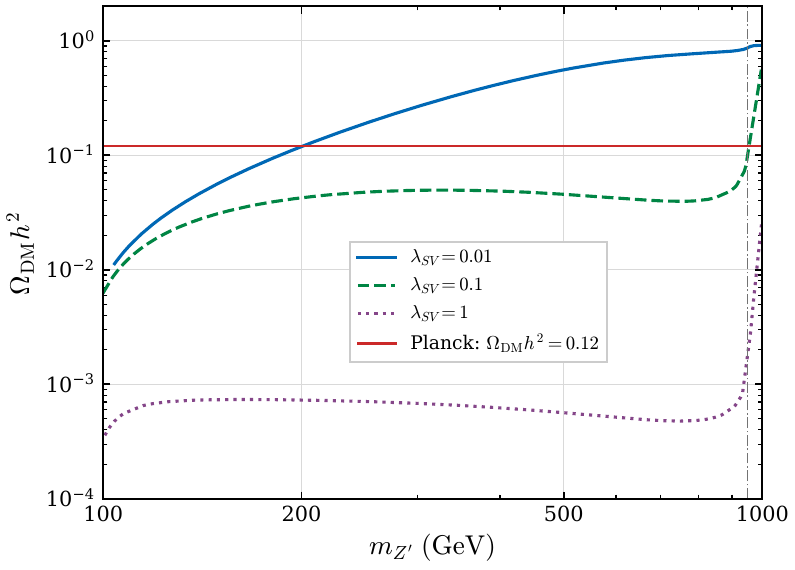}
\caption{DM relic density versus the dark-vector mass $m_{Z'}$ for $\lambda_{SV}=0.01$ (blue solid), $0.1$ (green dashed), and $1$ (purple dotted). Fixed inputs are $m_S=950\ \mathrm{GeV}$, $\lambda_{HS}=0.01$, $\lambda_{HV}=0.01$, $\lambda_S=0.1$, and $g_{SV}=0.1$. The vertical grey line marks $m_{Z'}=m_S=950\ \mathrm{GeV}$, the zero-velocity $Z'Z'$ threshold.}\label{fig:relic-mzp}
\end{figure}

Figure~\ref{fig:relic-mzp} isolates the dependence on the dark-vector mass and the scalar--vector quartic coupling. As expected, a larger $\lambda_{SV}$ lowers the relic abundance.
The relation to the underlying Lagrangian is most evident in panel (a) of Fig.~\ref{fig:annihilation}. Defining $C_{Z'}\equiv\kappa\cos\xi$ as the coefficient that projects the original dark field onto the physical $Z'$ in unitary gauge, the contact term includes $\lambda_{SV}C_{Z'}^2 S^2Z'_\mu Z'^{\mu}$ and yields a vertex $4i\lambda_{SV}C_{Z'}^2g^{\mu\nu}$. At fixed masses and mixing, its isolated squared amplitude thus scales as $\lambda_{SV}^2$. If this contribution dominates the thermally averaged depletion rate, the approximate freeze-out relation yields $\Omega h^2\propto\lambda_{SV}^{-2}$. However, Higgs exchange via panel (h), other open final states, and interference prevent this from being an exact scaling of the full calculation.

Varying the dark-vector mass modifies phase space, polarization, and mixing. Longitudinal modes strengthen the contact amplitude when the scalar is much heavier than the vector, but this enhancement diminishes and phase space contracts as the vector mass increases. This explains the possible rise in abundance at weak coupling near $950\ \mathrm{GeV}$, where depletion weakens as the $Z'Z'$ final state becomes kinematically inaccessible at zero velocity. At finite temperature, the high-energy tail can still produce slightly heavier vectors; such thermally accessible, zero-temperature-forbidden channels---also discussed in Ref.~\cite{DAgnolo:2015ujb}---are smoothed by thermal averaging while other open channels remain available. For large $\lambda_{SV}$, the contact diagram dominates and its threshold behavior largely sets the shape, whereas for smaller $\lambda_{SV}$ other contributions---Higgs exchange, $s$-channel vector exchange, and interference---become important, so full thermal rates and channel decomposition are needed to understand the variation. The flatter stronger-coupling curves arise because contact-dominated freeze-out occurs earlier and is less sensitive to the threshold region.

\begin{figure}[!htbp]
\centering
\includegraphics[width=0.7\linewidth]{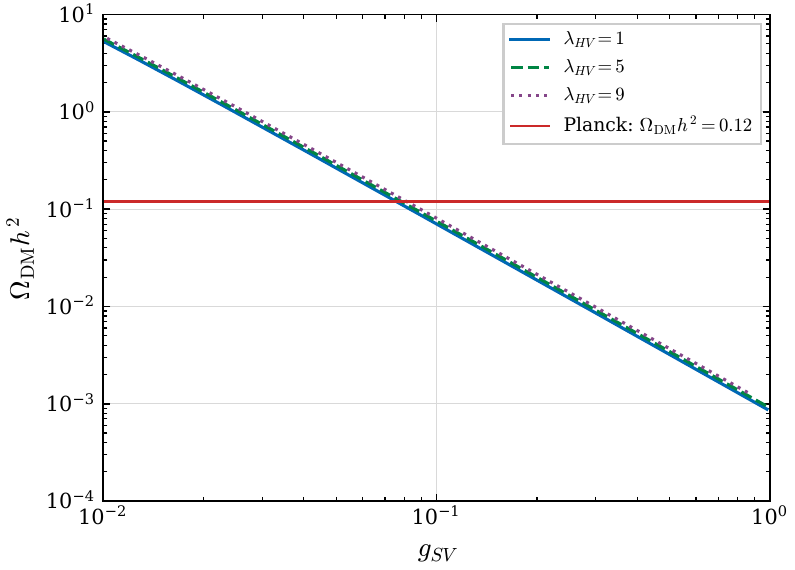}
\caption{DM relic density versus the derivative coupling $g_{SV}$ for $\lambda_{HV}=1$ (blue solid), $5$ (green dashed), and $9$ (purple dotted). Fixed inputs are $m_{Z'}=160\ \mathrm{GeV}$, $m_S=950\ \mathrm{GeV}$, $\lambda_{HS}=0.01$, $\lambda_{SV}=1.20226\times10^{-4}$, and $\lambda_S=1.2\times10^{-4}$.}\label{fig:relic-gsv}
\end{figure}

Figure~\ref{fig:relic-gsv} completes the relic-density analysis by varying $g_{SV}$ at three fixed Higgs--vector couplings. All three curves decrease monotonically over their sampled coupling intervals.
The curves are close but not identical. At $g_{SV}=0.5$, the corresponding values are approximately $0.003211$, $0.003435$, and $0.003684$. Thus increasing $\lambda_{HV}$ from $1$ to $9$ raises the abundance by about $15\%$ at these couplings, much less than the change induced by varying $g_{SV}$ across the scan. 

\subsection{Direct Detection}
Direct searches probe the nonrelativistic scattering of Galactic DM from detector nuclei. For the real scalar $S$, the leading spin-independent (SI) interaction in the zero-momentum-transfer limit is mediated by the Higgs portal. The quantity plotted below, $\sigma_{\mathrm{DM}-N}$, is a nucleon-normalized SI elastic cross section.

\begin{figure}[!htb]
\centering
\begin{tikzpicture}[x=1cm,y=1cm,scale=0.82,line width=.65pt,
  font=\small,   
  scalar/.style={dashed,dash pattern=on 3pt off 2.5pt},
  vector/.style={decorate,decoration={snake,amplitude=1.3pt,segment length=5pt}},
  fermion/.style={postaction={decorate},decoration={markings,mark=at position .53 with {\arrow{Stealth}}}}]
\foreach \x in {0,6.3}{
  \begin{scope}[shift={(\x,0)}]
  \draw[scalar] (0,2) -- (1.5,2) -- (3,2);
  \draw[fermion] (0,0) -- (1.5,0);
  \draw[fermion] (1.5,0) -- (3,0);
  \node[left] at (0,2) {$S$}; \node[right] at (3,2) {$S$};
  \node[left] at (0,0) {$N$}; \node[right] at (3,0) {$N$};
  \end{scope}
}
\draw[scalar] (1.5,2) -- (1.5,0);
\node[left] at (1.5,1) {$h$};
\draw[vector] (7.8,2) -- (7.8,0);
\node[left=3pt] at (7.8,1) {$Z,Z'$};
\node at (1.5,-.95) {(a) $t$-channel SM Higgs exchange};
\node at (7.8,-.95) {(b) $t$-channel $Z,Z'$ vector exchange};
\end{tikzpicture}
\caption{Elastic scalar DM--nucleon scattering diagrams: (a) $t$-channel SM Higgs exchange and (b) $t$-channel neutral-vector exchange, with $Z$ or $Z'$ as alternative mediators.}\label{fig:dd-diagrams}
\end{figure}
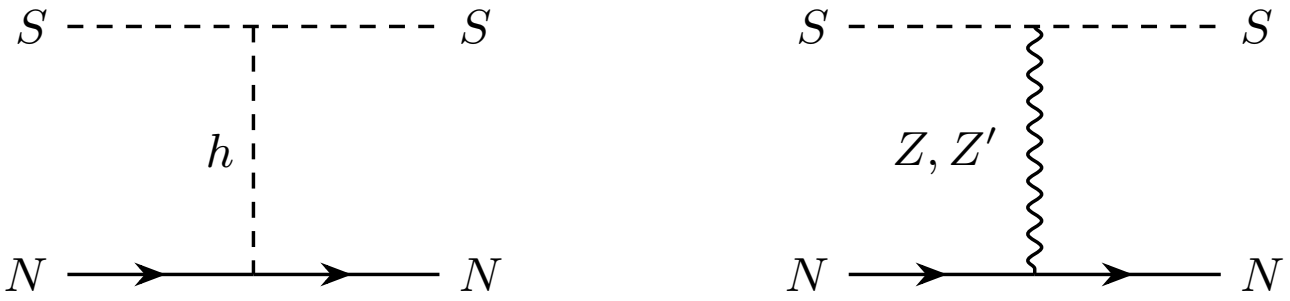

Figure~\ref{fig:dd-diagrams} shows the two exchange diagrams relevant to this discussion. In panel (a), the incoming scalar emits a virtual SM Higgs and remains a scalar, while the Higgs couples to the nucleon through its scalar quark and gluon matrix elements. Electroweak symmetry breaking generates an $hSS$ vertex proportional to $\lambda_{HS}\nu$, and the effective Higgs--nucleon coupling is proportional to $f_Nm_N/\nu$. Here $f_N$ is the scalar nucleon form factor and $m_N$ is the nucleon mass. The nuclear/hadronic matching and its uncertainty are discussed in Ref.~\cite{Hoferichter:2017olk}.

For elastic scattering $S(p)N(k)\to S(p')N(k')$, the transferred four-momentum is $q=p-p'=k'-k$ and the Mandelstam variable $t=q^2$. For $|t|\ll m_h^2$, the heavy Higgs propagator reduces to a contact interaction. Suppressing convention-dependent numerical factors, the SI cross section scale as
\begin{equation}\label{eq:dd-cross-section}
 \sigma_{\mathrm{SI}}^{N}\propto
 \frac{\lambda_{HS}^{2}f_N^{2}\mu_{SN}^{2}m_N^{2}}{m_h^{4}m_S^{2}}
 \propto\frac{\lambda_{HS}^{2}}{(m_S+m_N)^2},
\end{equation}
where $\mu_{SN}=m_Sm_N/(m_S+m_N)$ is the reduced mass. The second proportionality holds for fixed Higgs mass and nucleon inputs. In the scanned region $m_S\gg m_N$, this becomes
\begin{equation}\label{eq:dd-heavy-scaling}
 \sigma_{\mathrm{SI}}^{N}\propto\frac{\lambda_{HS}^{2}}{m_S^{2}}.
\end{equation}

The contribution associated with panel~(b) is negligible in the stated zero-momentum SI approximation. Because $S$ is a real scalar, the identity $S\partial_\mu S = \tfrac12\partial_\mu(S^2)$ dictates that the symmetrized $SSV_i$ vertex is proportional to the momentum transferred to the vector leg, $\Gamma^\mu_{SSV_i} \propto g_{SV}c_i q^\mu$. For elastic on-shell nucleons, the vector current is conserved, $q_\mu \bar{u}_N \gamma^\mu u_N = 0$, causing the amplitude to vanish in this limit; the full massive-vector propagator does not alter this conclusion. Consequently, this derivative portal does not yield an unsuppressed coherent $Z/Z'$ contribution, reinforcing that the effective scattering cross section remains governed almost exclusively by the Higgs portal.

\begin{figure}[!htb]
\centering
\includegraphics[width=0.7\linewidth]{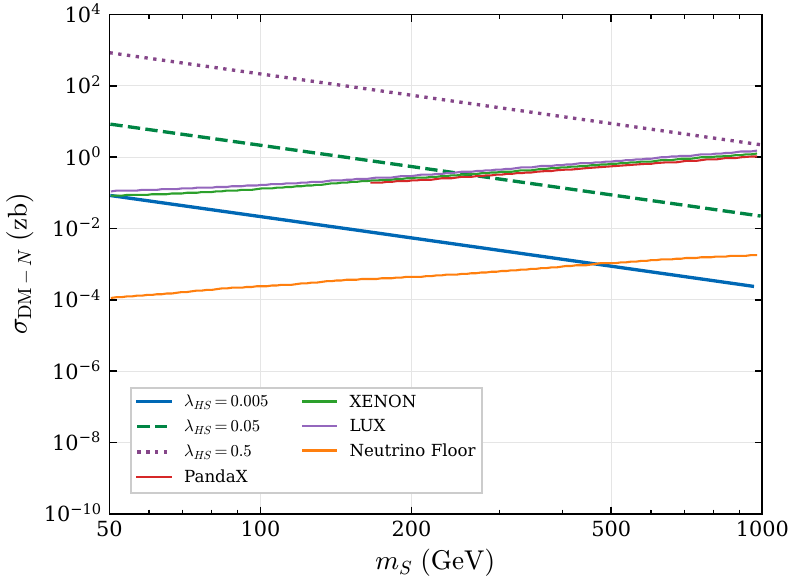}
\caption{Nucleon-DM scattering cross section versus $m_S$ for $\lambda_{HS}=0.005$ (blue solid), $0.05$ (green dashed), and $0.5$ (purple dotted). Fixed inputs are $m_{Z'}=160\ \mathrm{GeV}$, $\lambda_{SV}=0.1$, $\lambda_{HV}=0.01$, $\lambda_S=0.1$, and $g_{SV}=0.1$.}\label{fig:dd-ms}
\end{figure}

Figure~\ref{fig:dd-ms} demonstrates that the DM--nucleon cross section scales as $\sigma_{\mathrm{DM}-N}\propto\lambda_{HS}^2/(m_S+m_N)^2$. Numerical results obtained from \micrOMEGAs{} \cite{Belanger:2026asz} confirm this inverse-square mass dependence, and an independent check via the diagnostic product $Q\equiv\sigma_{\mathrm{DM}-N}(m_S+m_N)^2/\lambda_{HS}^2$ shows $Q$ is constant to within $2\times10^{-5}$ across all sampled masses and couplings. Because the vector interactions in panel~(b) vanish for a conserved nucleon current, $\lambda_{HS}$ and $m_S$ fully parameterize the leading zero-momentum SI cross section. Experimental constraints on SI WIMP--nucleon scattering under specified halo assumptions are provided by the complete LUX exposure \cite{LUX:2016ggv}, the LZ $4.2$ tonne-year analysis \cite{LZ:2024zvo}, the XENONnT $3.1$ tonne-year search \cite{XENON:2025vwd}, and the PandaX-4T $1.54$ tonne-year analysis \cite{PandaX:2024qfu}, while coherent neutrino--nucleus scattering sets a statistical background floor that can reduce sensitivity improvements with exposure \cite{Billard:2013qya,OHare:2021utq}. 

\begin{figure}[!ht]
\centering
\includegraphics[width=0.9\linewidth]{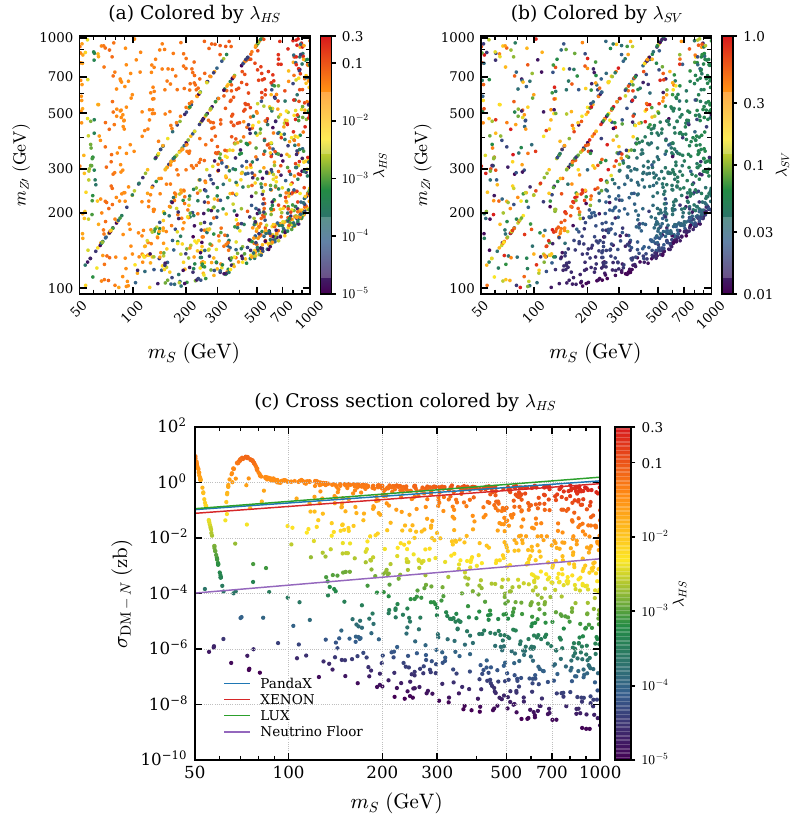}
\caption{Four parameters scan is presented. Panels~(a) and (b) display $m_{Z'}$ versus $m_S$, color-coded by $\lambda_{HS}$ and $\lambda_{SV}$, respectively, while panel~(c) shows the SI DM--nucleon cross section color-coded by $\lambda_{HS}$. The fixed inputs are $\lambda_{HV}=0.01$, $\lambda_S=0.01$, and $g_{SV}=0.1$, and the recorded abundances fall within $0.110011\leq\Omega_Sh^2\leq0.129988$.}\label{fig:combined-scan}
\end{figure}

Figure~\ref{fig:combined-scan} complements the previous one-parameter scans by showing how the Higgs portal and the scalar--vector quartic interaction jointly populate a common relic-abundance interval while producing widely different elastic cross sections. Panels~(a) and~(b) display the same mass pairs, color-coded by $\lambda_{HS}$ and $\lambda_{SV}$, respectively. For approximately $54\%$ of the sample ($m_{Z'}<m_S$), annihilation into two dark vectors is kinematically open at zero velocity, allowing the contact interaction in panel~(a) of Fig.~\ref{fig:annihilation} to assist efficient depletion even at small $\lambda_{HS}$; since its isolated rate scales as $\lambda_{SV}^2$, this offers a plausible origin for the coupling gradients in panel~(b), though the full rate also includes Higgs exchange, interference, and other final states. The diagonal accumulation along \(m_{Z'} \approx 2m_S\) reflects resonant kinematics driven by the derivative interaction \(g_{SV}S(\partial_\mu S)V'^\mu\), though a rigorous characterization of this Breit-Wigner structure requires a channel-resolved treatment incorporating finite-width effects, thermal averaging, and the momentum-dependent vertex.

Panel~(c) spans $1.32911\times10^{-9}\leq\sigma_{\mathrm{DM}-N}\ (\mathrm{zb})\leq8.85162$---almost ten orders of magnitude---despite the much narrower abundance interval. The progression from low- to high-cross-section points follows the Higgs-portal scaling of Eq.~\eqref{eq:dd-cross-section}. Using the diagnostic $Q$ with $m_N=0.939\ \mathrm{GeV}$ yields $\langle Q\rangle\simeq8.81510\times10^6\ \mathrm{zb}\,\mathrm{GeV}^2$, with a relative peak-to-peak spread of $2.58\times10^{-5}$ over the entire sample. Varying the vector mass and quartic coupling thus introduces no separately resolved dependence into these leading SI outputs; their influence on the distribution is indirect, entering through the parameter combinations represented in the relic-abundance sample.

The curved upper envelope and low-mass structure in panel~(c) are therefore not new resonances in elastic scattering. Unlike Fig.~\ref{fig:dd-ms}, where $\lambda_{HS}$ is held fixed along each curve, here it varies together with the masses. A dip near the Higgs-annihilation region can be associated with smaller portal couplings in a relic-selected sample without invoking a pole in the spacelike elastic Higgs propagator; away from that region, accessible dark-vector final states can also permit small portal couplings. The exact agreement with the two-parameter scattering law is the numerical evidence established here, while assigning individual branches to particular depletion processes would require a full channel decomposition.

\subsection{Indirect Detection}
\label{sec:indirect-detection}

Indirect searches probe DM annihilation through photons, charged cosmic rays, and other stable secondary particles produced in dark-matter-rich environments \cite{Gaskins:2016cha}. Because the relevant observable is a particle flux, it depends on the velocity distribution, the final-state spectrum, and the spatial distribution of DM, rather than on the annihilation cross section alone. For the present real scalar, Higgs-mediated SM final states and, when kinematically accessible, vector-pair and Higgs-pair production connect the interactions in Lagrangian~\eqref{eq:lagrangian} to these signals.

Although indirect detection provides valuable complementary probes of DM, the resulting constraints are generally less restrictive than those from direct detection within the framework considered here. Moreover, the observed cosmic-ray and gamma-ray excesses admit plausible astrophysical explanations, including contributions from pulsars and supernova remnants, without necessarily requiring DM annihilation \cite{Lee:2015fea,Conrad:2017pms,Murgia:2020dzu}. For this reason, we do not impose indirect detection constraints when delineating the viable parameter space. Instead, we present the predicted DM annihilation rates to illustrate the corresponding phenomenological features of the model.

\begin{figure}[!htbp]
\centering
\includegraphics[width=\textwidth]{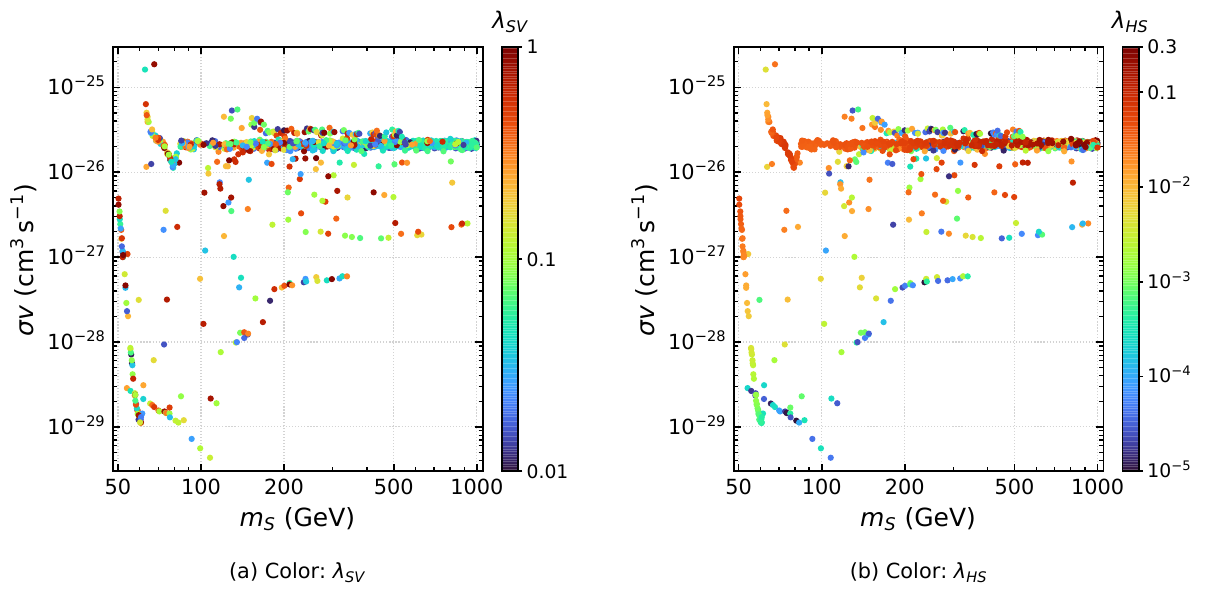}
\caption{Annihilation rates \(\sigma v\) versus scalar mass \(m_S\), colored by (a) \(\lambda_{SV}\) and (b) \(\lambda_{HS}\) with \(\lambda_{HV}=0.01\), \(\lambda_S=0.01\), and \(g_{SV}=0.1\).}\label{fig:indirect-scan}
\end{figure}

Figure~\ref{fig:indirect-scan} presents the annihilation rates for the same parameter points discussed in Fig.~\ref{fig:combined-scan}. The rates span from \(4.33455\times10^{-30}\) to \(1.86962\times10^{-25}\ \mathrm{cm^3\,s^{-1}}\), with a median of \(2.10331\times10^{-26}\ \mathrm{cm^3\,s^{-1}}\). A prominent band contains approximately \(83.6\%\) of the sample, between \(10^{-26}\) and \(3\times10^{-26}\ \mathrm{cm^3\,s^{-1}}\), comparable to familiar thermal-relic benchmarks whose precise values depend on the mass, particle properties, and cosmological assumptions \cite{Steigman:2012nb}.

The low-rate tail is concentrated at relatively small scalar masses. The roughly \(4.6\%\) of points below \(10^{-28}\ \mathrm{cm^3\,s^{-1}}\) all lie in the range \(53.8796\leq m_S\ (\mathrm{GeV})\leq134.961\), with \(1.03486\times10^{-5}\leq\lambda_{HS}\leq0.00439231\) and \(m_S<m_{Z'}\). More broadly, the roughly \(7.5\%\) of points below \(10^{-27}\ \mathrm{cm^3\,s^{-1}}\) lie below the zero-velocity threshold for on-shell \(Z'Z'\) production. Conversely, the roughly \(54\%\) of points with \(m_S>m_{Z'}\) have rates between \(7.60457\times10^{-27}\) and \(2.41265\times10^{-26}\ \mathrm{cm^3\,s^{-1}}\). These are sample correlations, not a definitive demonstration that closing this channel alone causes the suppression; other channels, interference, and the velocity prescription must also be considered. Thermally accessible but zero-velocity-forbidden channels can in principle separate the relic abundance from a low-velocity rate \cite{DAgnolo:2015ujb}, but establishing this for the present points would require a dedicated channel-resolved calculation.

Together with the direct-detection analysis, this figure illustrates how similar relic abundances can coexist with very different elastic or annihilation rates in a two-portal scan.

\subsection{Self Interaction}
\label{sec:self-interactions}

Elastic self-scattering $SS\to SS$ redistributes energy and momentum within a dark-matter halo without changing the number of dark-matter particles. Its astrophysical significance is therefore distinct from the annihilation rate that controls thermal freeze-out. Self-interactions can modify halo density profiles and shapes, but the connection between a particle-physics cross section and these observables depends on the relative-velocity distribution, angular dependence, halo assembly, and baryonic gravitational potential \cite{Tulin:2017ara}.

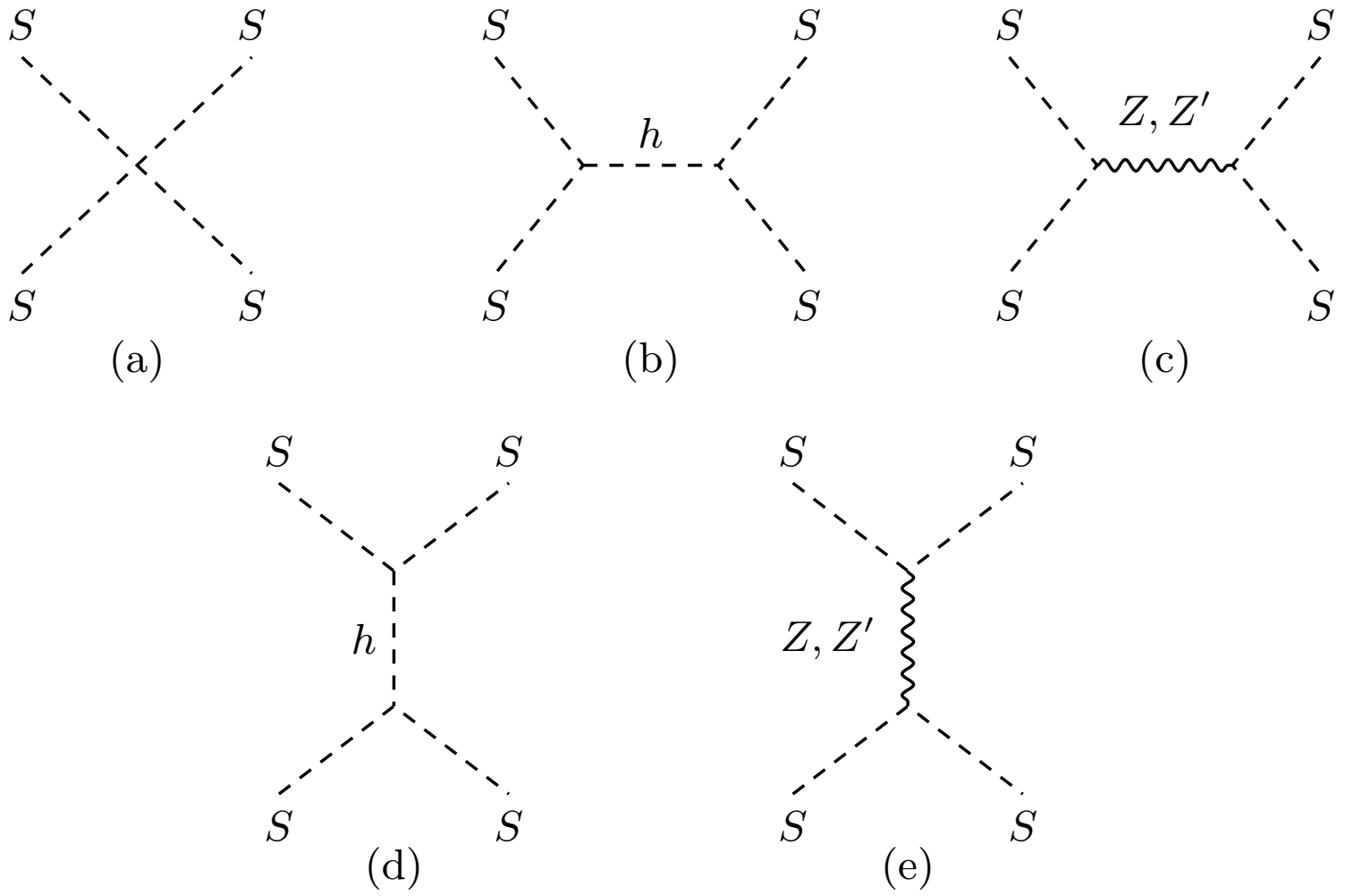
\begin{figure}[!htb]
\centering
\begin{tikzpicture}[x=1cm,y=1cm,line width=.65pt,
 scalar/.style={dashed,dash pattern=on 3pt off 2.5pt},
 vector/.style={decorate,decoration={snake,amplitude=1.2pt,segment length=4.5pt}},
 every node/.style={font=\small}]
\begin{scope}[shift={(0,0)}]
 \draw[scalar] (-.85,.8)--(.85,-.8);
 \draw[scalar] (-.85,-.8)--(.85,.8);
 \foreach \x in {-.85,.85}{\node[above] at (\x,.8) {$S$};\node[below] at (\x,-.8) {$S$};}
 \node at (0,-1.45) {(a)};
\end{scope}
\foreach \x in {3.8,7.6}{
 \begin{scope}[shift={(\x,0)}]
 \draw[scalar] (-1.15,.8)--(-.5,0)--(-1.15,-.8);
 \draw[scalar] (1.15,.8)--(.5,0)--(1.15,-.8);
 \foreach \a in {-1.15,1.15}{\node[above] at (\a,.8) {$S$};\node[below] at (\a,-.8) {$S$};}
 \end{scope}
}
\draw[scalar] (3.3,0)--(4.3,0);\node[above] at (3.8,0) {$h$};\node at (3.8,-1.45) {(b)};
\draw[vector] (7.1,0)--(8.1,0);\node[above=3pt] at (7.6,0) {$Z,Z'$};\node at (7.6,-1.45) {(c)};
\foreach \x in {1.9,5.7}{
 \begin{scope}[shift={(\x,-3.5)}]
 \draw[scalar] (-.85,1.15)--(0,.5)--(.85,1.15);
 \draw[scalar] (-.85,-1.15)--(0,-.5)--(.85,-1.15);
 \foreach \a in {-.85,.85}{\node[above] at (\a,1.15) {$S$};\node[below] at (\a,-1.15) {$S$};}
 \end{scope}
}
\draw[scalar] (1.9,-3)--(1.9,-4);\node[left] at (1.9,-3.5) {$h$};\node at (1.9,-5.2) {(d)};
\draw[vector] (5.7,-3)--(5.7,-4);\node[left=3pt] at (5.7,-3.5) {$Z,Z'$};\node at (5.7,-5.2) {(e)};
\end{tikzpicture}

\caption{Representative tree-level diagrams for elastic dark-matter self-scattering $SS\to SS$: (a) the scalar quartic contact interaction, (b) $s$-channel Higgs exchange, (c) $s$-channel $Z/Z'$ exchange, (d) $t$-channel Higgs exchange, and (e) $t$-channel $Z/Z'$ exchange. The crossed $u$-channel counterparts of (d) and (e) are required for identical external scalars and are implicit.}\label{fig:self-diagrams}
\end{figure}

For elastic scattering $S(p_1)S(p_2)\to S(p_3)S(p_4)$, we use $s=(p_1+p_2)^2$, $t=(p_1-p_3)^2$, and $u=(p_1-p_4)^2$, with $s+t+u=4m_S^2$ for on-shell external scalars. The total elastic cross section is denoted by $\sigma_{SS}$. Panel (a) of Fig.~\ref{fig:self-diagrams} follows from the potential term $\lambda_S S^4/4$. Panels (b) and (d), together with the crossed Higgs graph, contain two $hSS$ vertices, each proportional to $\lambda_{HS}\nu$. The couplings $\lambda_{SV}$ and $\lambda_{HV}$ contain two vector legs; they do not generate an additional single-vector tree-level exchange between two scalar pairs. They can affect other processes, loop corrections, and the vector-sector parameters, but they are not substitutes for the derivative vertices in panels (c) and (e).

The contact and Higgs contributions can be summarized by the interpretive dependences
\begin{equation}\label{eq:self-scalar-scaling}
\begin{aligned}
 \mathcal M_{4S}&\propto\lambda_S,\\
 \mathcal M_h&\propto\lambda_{HS}^2\nu^2
 \left[\frac{1}{s-m_h^2}+\frac{1}{t-m_h^2}
                         +\frac{1}{u-m_h^2}\right].
\end{aligned}
\end{equation}
The propagator expression is a tree-level, off-pole illustration. Near $s=m_h^2$, a consistent Higgs-width prescription and the halo velocity distribution must be retained. The physical prediction requires the coherent sum with the vertex signs fixed by the Lagrangian. Away from the Higgs pole, the nonrelativistic limits $s\to4m_S^2$ and $t,u\to0$ make the leading contact and Higgs amplitudes approximately independent of speed. Near $m_S=m_h/2$, in contrast, even small changes in the collision energy can matter.

The vector graphs require the same real-scalar qualification as in the preceding sections. With $R_Z=-\kappa\sin\xi$ and $R_{Z'}=\kappa\cos\xi=C_{Z'}$, each symmetrized $SSV_i$ vertex is proportional to $g_{SV}R_iq^\mu$, where $q$ enters the vector leg. 
For identical scalars the $s$, $t$, and $u$ graphs must all be included. Their vector contributions share the same crossing coefficient, so their sum has the dependence
\begin{equation}\label{eq:self-vector-scaling}
 \mathcal M_{\mathrm{der}}
 \propto g_{SV}^2\left(\frac{R_Z^2}{m_Z^2}
                    +\frac{R_{Z'}^2}{m_{Z'}^2}\right)(s+t+u)
 \propto g_{SV}^2m_S^2\left(\frac{R_Z^2}{m_Z^2}
                    +\frac{R_{Z'}^2}{m_{Z'}^2}\right).
\end{equation}
Thus the complete on-shell tree-level derivative contribution is angle independent and has no propagating-vector pole. Although the individual $t$-channel term vanishes as $t\to0$, the full self-scattering amplitude need not vanish in the nonrelativistic limit because of the $s$-channel contribution.

Suppressing phase-space normalization constants, the nonrelativistic elastic cross section per unit mass has the interpretive scaling
\begin{equation}\label{eq:self-total-scaling}
 \frac{\sigma_{SS}}{m_S}\propto\frac{1}{m_S^3}
 \int d\Omega\,
 \left|\mathcal M_{4S}+\mathcal M_h+\mathcal M_{\mathrm{der}}\right|^2.
\end{equation}
For contact dominance this reduces to $\sigma_{SS}/m_S\propto\lambda_S^2/m_S^3$. For the derivative contribution alone, at fixed vector masses and mixing, it instead scales as $g_{SV}^4m_S(R_Z^2/m_Z^2+R_{Z'}^2/m_{Z'}^2)^2$. These limits clarify why increasing the scalar mass need not have the same effect in every coupling regime. Interference and Higgs exchange can change the result, and increasing couplings to enhance scattering must be checked against perturbative unitarity and the validity of the vector interactions, not merely a nominal coupling cutoff.

In this work, the total elastic \(2\to2\) scattering cross section is evaluated using the \micrOMEGAs{} routine \texttt{cs22Pcm} at a fixed centre-of-mass momentum,
\begin{equation}
    p_{\mathrm{CM}}=10^{-3}m_S,
    \qquad
    v_{\mathrm{rel}}\simeq
    \frac{2p_{\mathrm{CM}}}{m_S}
    =2\times10^{-3}c
    \simeq 600\ \mathrm{km\,s^{-1}},
    \label{eq:self-momentum}
\end{equation}
where the relative velocity is obtained within the nonrelativistic approximation. The routine returns the cross section in natural units, \(\mathrm{GeV}^{-2}\), which is subsequently converted into conventional units and expressed as the self-interaction cross section per unit mass, \(\sigma_{SS}/m_S\), in \(\mathrm{cm^2\,g^{-1}}\). We use the conversion
\begin{equation}
    1\ \mathrm{GeV}^{-3}
    \simeq 2.18\times10^{-4}\ 
    \mathrm{cm^2\,g^{-1}},
\end{equation}
Thus, the reported quantity corresponds to the total elastic cross section at a single characteristic velocity, rather than a halo-averaged, transfer, or viscosity cross section.

For comparison with astrophysical constraints, the commonly adopted value \(\sigma_{SS}/m_S\sim1\ \mathrm{cm^2\,g^{-1}}\) serves as a representative cluster-scale benchmark rather than a universal exclusion limit. In particular, Bullet Cluster analyses yield bounds that depend on the adopted merger and scattering assumptions \cite{Randall:2008ppe}. Similarly, the values \(0.1\) and \(1\ \mathrm{cm^2\,g^{-1}}\) considered in cosmological simulations by Rocha et al.~\cite{Rocha:2012jg} are simulation inputs, while halo phenomenology suggests a velocity-dependent self-interaction strength, with characteristic values varying between cluster and dwarf-galaxy scales \cite{Kaplinghat:2015aga}. Thus, these reference values should be interpreted in the context of the relevant astrophysical systems and characteristic velocities.

\begin{figure}[!ht]
\centering
\includegraphics[width=0.7\linewidth]{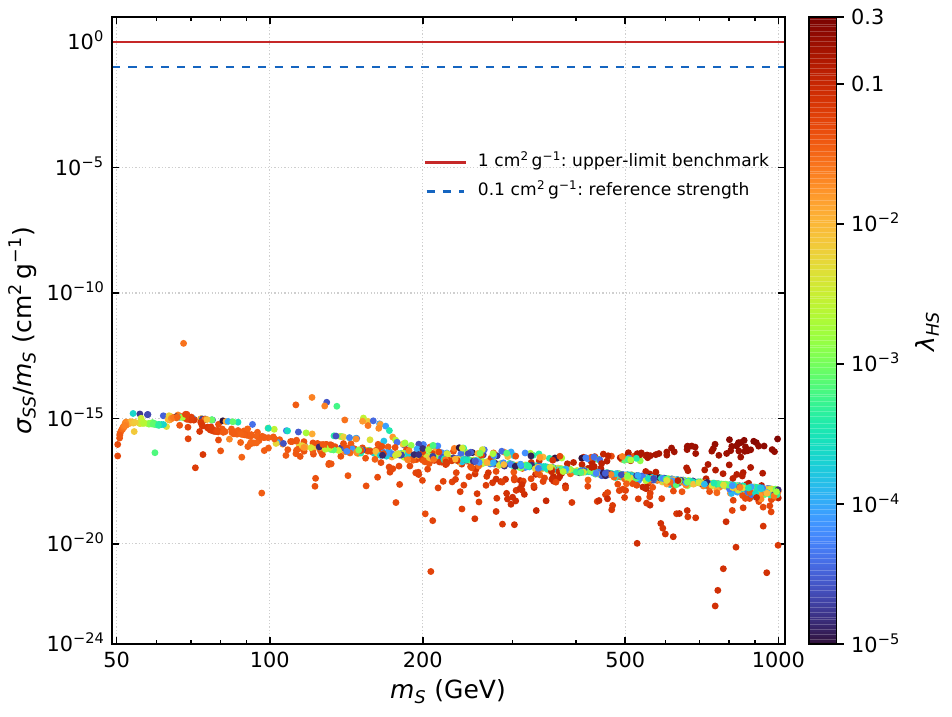}
\caption{Elastic self-scattering cross section per unit scalar mass. The fixed inputs are $\lambda_{HV}=0.01$, $\lambda_S=0.01$, and $g_{SV}=0.1$. The solid red line marks the representative cluster-scale upper-limit benchmark $1\ \mathrm{cm^2\,g^{-1}}$, and the dashed blue line marks the reference strength $0.1\ \mathrm{cm^2\,g^{-1}}$.}\label{fig:self-scan}
\end{figure}

Figure~\ref{fig:self-scan} displays the elastic self-scattering cross section per unit mass, $\sigma_{SS}/m_S$, for the same parameter points as in Fig.~\ref{fig:combined-scan}. The recorded strengths span from $3.34442\times10^{-23}$ to $9.76642\times10^{-13}\ \mathrm{cm^2\,g^{-1}}$, covering approximately $10.5$ orders of magnitude. Most points form a declining band, while a subset at larger portal coupling extends below this band and, at high mass, above it. The overall downward trend with increasing mass is consistent with kinematic suppression from the contact interaction ($\propto \lambda_S^2/m_S^3$), whereas the visible scatter reflects a projection of the multivariable scan, influenced by the varying Higgs portal, longitudinal-vector terms, and destructive interference. Because all values lie many orders of magnitude below both the $1\ \mathrm{cm^2\,g^{-1}}$ upper-limit benchmark and the $0.1\ \mathrm{cm^2\,g^{-1}}$ reference strength, this sample implies an effectively collisionless DM halo and offers no resolution to small-scale structure tensions.

\section{Collider Signatures} \label{section4}
\label{sec:colliders}
\subsection{Invisible Higgs Decay}
\label{sec:invisible-higgs}

\begin{figure}[!ht]
\centering
\begin{tikzpicture}[x=1cm,y=1cm,line width=.75pt,
 scalar/.style={dashed},
 vector/.style={decorate,decoration={snake,amplitude=1pt,segment length=5pt}},
 every node/.style={font=\small}]
\begin{scope}[shift={(0,0)}]
\draw[scalar] (0,0)--(1.3,0) node[midway,above] {$h$};
\draw[scalar] (1.3,0)--(2.5,.8) node[right] {$S$};
\draw[scalar] (1.3,0)--(2.5,-.8) node[right] {$S$};
\fill (1.3,0) circle (1.2pt);
\node at (1.25,-1.35) {(a) $h\to SS$};
\end{scope}
\begin{scope}[shift={(5,0)}]
\draw[scalar] (0,0)--(1.3,0) node[midway,above] {$h$};
\draw[vector] (1.3,0)--(2.5,.8) node[right] {$Z'$};
\draw[vector] (1.3,0)--(2.5,-.8) node[right] {$Z'$};
\fill (1.3,0) circle (1.2pt);
\node at (1.25,-1.35) {(b) $h\to Z'Z'$};
\end{scope}
\end{tikzpicture}
\caption{Feynman diagrams for the invisible Higgs decays: (a) $h\to SS$ mediated by the Higgs portal coupling $\lambda_{HS}$, and (b) $h\to Z'Z'$ mediated by the scalar-vector quartic coupling $\lambda_{HV}$. In our benchmarks, channel (b) is kinematically forbidden as $m_{Z'} > m_h/2$.}
\label{fig:collider-diagrams}
\end{figure}
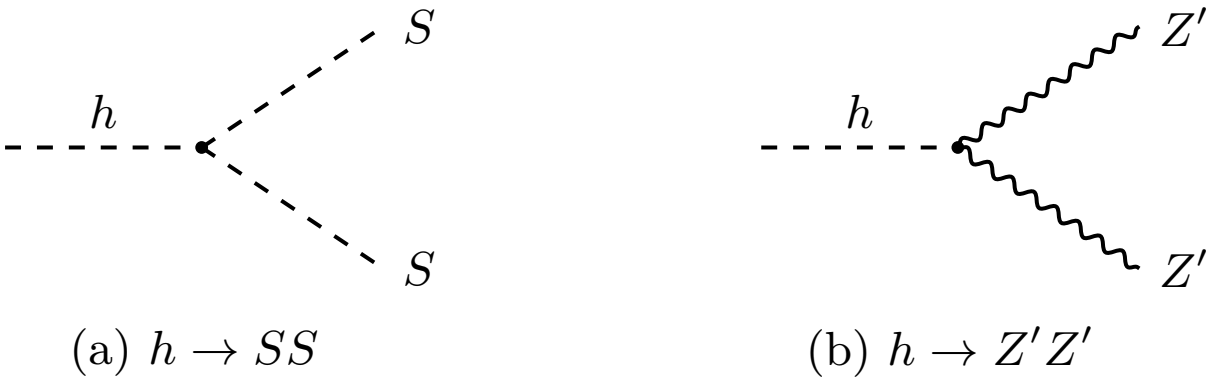

For scalar masses below the kinematic threshold, $m_S < m_h/2$, the Higgs portal permits the invisible decay $h\to SS$. The partial width for this channel is
\begin{equation}\label{eq:collider-width}
 \Gamma(h\to SS) = \frac{\lambda_{HS}^2 \nu^2}{32\pi m_h} \sqrt{1-\frac{4m_S^{2}}{m_h^{2}}},
\end{equation}
where $\nu \approx 246\ \mathrm{GeV}$ is the Higgs vacuum expectation value. Additionally, the scalar-vector quartic coupling allows the decay into dark photons, $h\to Z'Z'$, with the partial width
\begin{equation}\label{eq:collider-width-zz}
 \Gamma(h\to Z'Z') = \frac{\lambda_{HV}^2 \nu^2 (\kappa \cos \xi)^4}{64\pi m_h} \sqrt{1-\frac{4m_{Z'}^{2}}{m_h^{2}}} \left(1 - \frac{4m_{Z'}^{2}}{m_h^{2}} + \frac{12m_{Z'}^{4}}{m_h^{4}}\right).
\end{equation}
In our benchmark scenario, because $m_{Z'} > m_h/2 \approx 62.5\ \mathrm{GeV}$, the $h\to Z'Z'$ channel is kinematically forbidden, and its width is identically zero. The invisible branching ratio is therefore determined solely by the scalar channel:
\begin{equation}\label{eq:collider-br}
\mathrm{BR}(h\to SS) = \frac{\Gamma(h\to SS)}{\Gamma_{\mathrm{SM}} + \Gamma(h\to SS)},
\end{equation}
where $\Gamma_{\mathrm{SM}} \approx 4.1\ \mathrm{MeV}$ is the SM Higgs width. In our numerical evaluation, the \micrOMEGAs{} routine \texttt{pWidth} is used to compute the total Higgs width and decay table, while the $SS$ branching fraction is extracted via \texttt{findBr}. The corresponding decay diagrams are shown in Fig.~\ref{fig:collider-diagrams}.

\begin{figure}[!ht]
\centering
\includegraphics[width=0.7\linewidth]{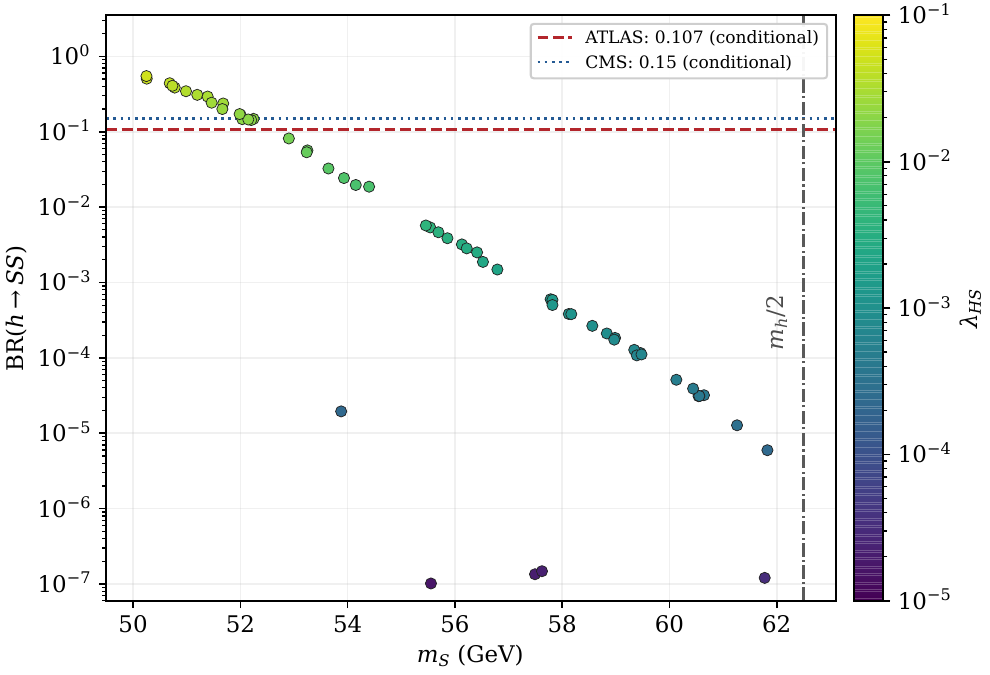}
\caption{Invisible branching ratio $\mathrm{BR}(h\to SS)$ versus scalar mass, colored by $\lambda_{HS}$. Fixed inputs are $\lambda_{HV}=0.01$, $\lambda_S=0.01$, and $g_{SV}=0.1$. The vertical line marks $m_h/2$. The horizontal lines show the conditional observed 95\% confidence-level references 0.107 from ATLAS \cite{ATLAS:2023tkt} and 0.15 from the CMS combination \cite{CMS:2023sdw}.}\label{fig:invisible-scan}
\end{figure}

The corresponding branching ratios are shown in Fig.~\ref{fig:invisible-scan} for the same parameter points as in Fig.~\ref{fig:combined-scan}, restricted to the kinematic regime $m_S < m_h/2$. The ATLAS combination reports the observed bound $\mathrm{BR}(h\to\mathrm{invisible})<0.107$ at $95\%$ confidence level under its production assumptions \cite{ATLAS:2023tkt}. As an independent comparison, CMS reports a combined observed bound of $0.15$ assuming SM Higgs production cross sections \cite{CMS:2023sdw}.

\subsection{Probing Kinetic Mixing}
\label{sec:kinetic_reconstruction}

\begin{figure}[!htbp]
\centering
\includegraphics[width=0.7\linewidth]{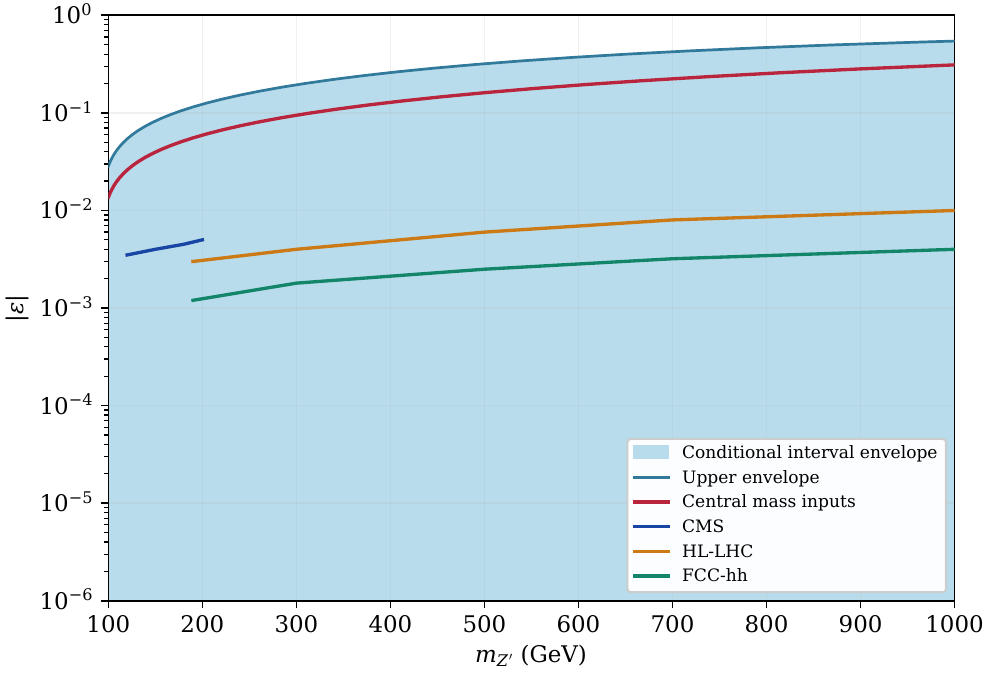}
\caption{Conditional interval envelope of $|\epsilon|$ versus the heavy dark photon mass. The blue shading is the image of the selected mass intervals; its upper edge is the interval maximum. The red curve uses the central mass inputs. The solid blue CMS series is restricted to $120$--$200$~GeV~\cite{CMS:2019buh}; the orange HL-LHC and green FCC-hh series are prospective projections~\cite{Fabbrichesi:2020wbt,Curtin:2014cca,FCC:2018byv}.}
\label{fig:kinetic-mixing}
\end{figure}

The kinetic portal in Lagrangian~\eqref{eq:lagrangian} connects hypercharge to the additional Abelian gauge field, with $\epsilon$ treated as an independent Lagrangian parameter. While fixing the physical mass $m_{Z'}$ does not determine $\epsilon$ on its own, its mass-dependent magnitude can be conditionally reconstructed from specified electroweak inputs. The resulting tree-level envelope in Figure~\ref{fig:kinetic-mixing} represents a model-dependent trajectory, not a universal dark-photon prediction or an experimentally allowed band. General discussions of kinetic mixing and collider constraints are given in Refs.~\cite{Fabbrichesi:2020wbt,CMS:2019buh,Curtin:2014cca,Hook:2010tw}.

Using the parameter space definitions, the mixing parameter $\delta$ is related to the physical masses by 
\begin{equation}
 \delta=-\frac{\Delta^2}{\sqrt{\sin^2\theta_W m_{Z_0}^4+\Delta^4}},
 \label{eq:epsilon-reconstruction-short}
\end{equation}
where $\Delta^2$ is defined in Eq.~\eqref{2-16}, and the kinetic mixing parameter is $\epsilon = \delta \cos\theta_W$. Kinetic-term positivity requires $|\delta|<1$. The reconstruction simultaneously fixes the dark vector mass parameter $M^2$ via Eq.~\eqref{2-16}, yielding a conditional trajectory in parameter space. A real reconstruction requires the mass ordering $m_Z^2\leq m_{Z_0}^2\leq m_{Z'}^2$; outside this domain, no real solution exists. The mixing vanishes exactly at both endpoints: $m_{Z_0}=m_Z$ and $m_{Z'}=m_{Z_0}$. At the latter, the heavier state reduces to the unmixed electroweak-basis state. Consequently, a precision fit must test the eigenvectors as well as the eigenvalues near these endpoints.

To generate Figure~\ref{fig:kinetic-mixing}, we map selected mass intervals while keeping $m_W=80.377~\mathrm{GeV}$ fixed, taking
\begin{equation}
\begin{aligned}
m_Z&\in[91.1859,\,91.1899]~\mathrm{GeV},\\
m_{Z_0}&\in[91.161,\,91.239]~\mathrm{GeV},\\
c_W&=m_W/m_{Z_0},\qquad s_W^2=1-c_W^2.
\end{aligned}
\label{eq:kinetic-interval-inputs}
\end{equation}
The central inputs are $m_Z=91.1879~\mathrm{GeV}$ and $m_{Z_0}=91.200~\mathrm{GeV}$. The $m_W$ value is the central PDG 2022 fit, $80.377\pm0.012~\mathrm{GeV}$~\cite{ParticleDataGroup:2022pth}. The $m_Z$ input, $91.1879\pm0.0020~\mathrm{GeV}$, is an analysis choice; PDG 2024 lists $91.1880\pm0.0020~\mathrm{GeV}$ and the LEP combination $91.1876\pm0.0021~\mathrm{GeV}$~\cite{ParticleDataGroup:2024cfk}. The assignment $m_{Z_0}=91.200\pm0.039~\mathrm{GeV}$ uses the SM full indirect determination from Table~IV of Ref.~\cite{deBlas:2021wap}. 

The intervals in Eq.~\eqref{eq:kinetic-interval-inputs} define a rectangular input domain before physical-branch restriction. No joint likelihood is used, so its image is an algebraic envelope. Because $c_W=m_W/m_{Z_0}$ is derived, changes in $m_{Z_0}$ already induce changes in $c_W$; they must not be double-counted as independent weak-angle uncertainties. A physical precision bound would require matching the pre-mixing parameter to the fitted observable, including renormalization and correlations~\cite{Curtin:2014cca,Hook:2010tw,deBlas:2021wap,Loizos:2023xbj}.

For each $100\leq m_{Z'}/\mathrm{GeV}\leq1000$, only physical mass pairs satisfying $m_Z\leq m_{Z_0}\leq m_{Z'}$ are retained. Because the $m_Z$ and $m_{Z_0}$ intervals overlap, $m_{Z_0}=m_Z$ is kinematically possible throughout the heavy-mass range. Since the mixing vanishes at this point, the exact lower envelope is identically zero. The maximum occurs at $m_Z=91.1859~\mathrm{GeV}$ and $m_{Z_0}=91.239~\mathrm{GeV}$, with the upper envelope rising from $0.02848$ at $100~\mathrm{GeV}$ to $0.54473$ at $1000~\mathrm{GeV}$. The central-input red curve is neither the lower bound nor a joint best fit.

Figure~\ref{fig:kinetic-mixing} also displays the supplied CMS, HL-LHC, and FCC-hh series, associated with the review in Ref.~\cite{Fabbrichesi:2020wbt}; collider context is provided by Refs.~\cite{CMS:2019buh,Curtin:2014cca}. The CMS search~\cite{CMS:2019buh} uses $137~\mathrm{fb}^{-1}$ at $\sqrt{s}=13~\mathrm{TeV}$. The HL-LHC and FCC-hh curves are prospective benchmarks ($3~\mathrm{ab}^{-1}$ and $20~\mathrm{ab}^{-1}$) rather than observed exclusions. Broader collider programmes are described in Refs.~\cite{CidVidal:2018eel,FCC:2018byv}.

The central-input curve and upper envelope lie above the small-mixing benchmarks, but the envelope extends continuously down to zero. The entire blue region therefore cannot be excluded, nor does its intersection with a benchmark establish viability. We emphasize that the relations above are valid only at tree level and neglect loop-induced corrections, renormalization-group running, and correlations among the electroweak inputs; a dedicated precision fit, matching the pre-mixing parameters to the fitted observables, would be required before any quantitative exclusion can be claimed. Accordingly, the interval envelope is a qualitative, model-dependent guide rather than a detector-level constraint; a justified experimental test would require full production and decay rates and the search likelihood, which we leave to future works.

\section{Conclusion}
\label{section5}

In this work, we have investigated the phenomenology of a minimal scalar dark matter model incorporating Higgs and Stückelberg portals, together with kinetic mixing between the dark and hypercharge gauge sectors. Using \LanHEP{}, \CalcHEP{}, and \micrOMEGAs{}, we have examined the thermal relic abundance, direct and indirect detection, dark matter self-interactions, and collider signatures.
Our results demonstrate that the relic abundance is strongly influenced by the interplay between the portal couplings, resonant annihilation, and the opening of additional annihilation channels. In particular, the Higgs portal plays an important role in determining both the thermal relic density and the spin-independent dark matter--nucleon scattering cross section.

We have also presented the predicted annihilation rates without using indirect-detection measurements to exclude parameter points, given the possible astrophysical origins of the observed cosmic-ray and gamma-ray excesses. Furthermore, our self-interaction analysis yields cross sections per unit mass many orders of magnitude below the commonly adopted astrophysical reference values, indicating effectively collisionless dark matter within the parameter space considered.

Finally, we have examined the invisible Higgs decay $h\to SS$ and the mass-dependent behavior of the kinetic-mixing parameter. These provide complementary probes of the model, although the latter requires a dedicated electroweak precision analysis for a quantitative assessment of experimental constraints.
Overall, the results illustrate the complementary roles of the Higgs and Stückelberg portals in scalar dark matter phenomenology and show how relic-density, direct-detection, and collider observables can jointly probe this framework.

\providecommand{\href}[2]{#2}\begingroup\raggedright\endgroup

\end{document}